\documentclass[aip,rsi,amsmath,amssymb,preprint]{revtex4-2}
\usepackage{float}
\usepackage{graphicx}
\usepackage{xcolor}
\usepackage[export]{adjustbox}
\usepackage[utf8]{inputenc}
\usepackage{bm}
\usepackage[colorlinks=True,citecolor=blue,urlcolor=blue,]{hyperref}
\usepackage{indentfirst}
\usepackage{mciteplus}

\begin{document}

\title{
Active particles in a flat channel with soft obstacles manifest a finite current and anomalous diffusion
}

\author{Ankit Gupta} 
\thanks{ankitgupta@kgpian.iitkgp.ac.in}

\author{Rahul Sinha} 
\thanks{rahulsinha@kgpian.iitkgp.ac.in}

\author{P. S. Burada }
\thanks{Corresponding author: psburada@phy.iitkgp.ac.in}
\affiliation{Department of Physics, Indian Institute of Technology Kharagpur, Kharagpur 721302, India}

\date{\today}

\begin{abstract}
The transport of self-propelled microorganisms and synthetic microswimmers through porous media plays a vital role in environmental, biological, and engineering processes. 
In this work, we investigate the diffusive nature of non-interacting active Brownian particles (ABPs) in a two-dimensional (2D) flat channel containing randomly distributed soft obstacles.
 Interestingly, the mean particle velocity exhibits a robust non-monotonic dependence on obstacle stiffness $k$, with a maximum at an intermediate value of $k$ across different realizations of the disordered obstacle landscape. 
Furthermore, we show that $k$ governs the transition from diffusive motion to trapping through a competition between obstacle-induced confinement and noise-assisted escape, leading to anomalous diffusion at intermediate $k$. 
Here, the onset of localization is governed primarily by the translational diffusion $D_t$, which controls noise-assisted escape from obstacle-induced traps, whereas rotational diffusion $D_r$ mainly modifies the orientational persistence and the intermediate anomalous-diffusion regime.
Our results help elucidate fundamental diffusive transport in disordered environments such as porous media and biological systems. 
\end{abstract}

\maketitle
\section{Introduction}

Self-propelled entities, ranging from swimming microorganisms to synthetic Janus colloids, continuously convert stored or environmental energy into persistent motion and therefore operate far from thermal equilibrium. This sustained energy consumption enables behaviors that are absent in passive equilibrium systems, including boundary accumulation, rectification by patterned substrates, and anomalous diffusion~\cite{Marchetti2013,Elgeti2015,Bechinger2016,Berthier2019}. 
In realistic settings, however, ABPs often navigate confined, structurally heterogeneous environments, such as porous media, microfabricated channels, and crowded obstacles.
In such environments, particle dynamics is governed by the interplay between persistent self-propulsion, stochastic fluctuations, and repeated interactions with surrounding obstacles. These competing mechanisms give rise to scattering, transient trapping, and confinement, making the long-time transport properties fundamentally different from those in free space. Consequently, understanding how disorder regulates active transport has become a central problem in active matter.

Considerable theoretical and experimental effort has therefore been devoted to understanding the motion of ABPs in disordered environments.
In randomly structured media, ABPs often exhibit a characteristic hop-and-trap dynamics~\cite{Bhattacharjee2019,Modica2022,Marbach2026}, alternating between persistent motion and transient trapping by obstacles~\cite{PhysRevLett.117.198001}. Such systems are often modeled as Lorentz gases~\cite{Hoefling2008,Zeitz2017} with rigid obstacles, where particle dynamics are governed by obstacle density, geometry, and percolation effects~\cite{Mertens2012,Zeitz2017,Morin2017}. Above a critical obstacle density, long-time transport can be arrested entirely, leading to localization. Related studies have reported non-monotonic transport in active systems, including optimal particle flux and diffusion arising from the competition between persistent motion and obstacle-induced trapping, as well as optimal spreading in porous media and slit-like confinement~\cite{Reichhardt2018,Bertrand2018,Kurzthaler2021,Pietrangeli2024, Pietrangeli25}, and non-monotonic diffusion of biased active particles in narrow confinement~\cite{Sinha26}. Recent work has also highlighted persistence-induced self-trapping, suppression of diffusion, and activity-dependent cage escape in random obstacle environments~~\cite{Reichhardt2026, Modica2022, Zheng25}. Although these models successfully describe geometric confinement and crowding effects, they generally assume rigid obstacles.

The rigid-obstacle assumption underlying these models is rarely satisfied in biologically and technologically relevant settings, where the surrounding medium is often soft, deformable, and mechanically heterogeneous, with a mechanical response comparable to the forces exerted by ABPs. For example, microorganisms moving through porous soil~\cite{Cortis2004}, bacteria traversing mucus layers and the digestive tract~\cite{Otte2021}, and cells migrating through tissues and extracellular matrices~\cite{Engstler2007} all encounter obstacles that deform, reorganize, or actively respond to the forces exerted on them~\cite{Alvarado2026}. Previous studies have demonstrated that the mechanical properties of porous media and extracellular matrices can regulate bacterial and cellular motility~\cite{Bhattacharjee2018,Caballero2015,Lo2000,Marbach2026}. These observations motivate the investigation of active-particle transport beyond the rigid-obstacle limit, where particle–obstacle interactions have finite strength.

It has been reported that cells respond to extracellular matrix stiffness, and that microswimmers alter their trajectories through mechanical interactions with confining structures~\cite{Caballero2015,Lo2000,Schakenraad2020,Gupta2025}. 
In this regard, it is natural to ask how the ABPs behave in the presence of soft obstacles. 
But how obstacle softness regulates the long-time dynamics of ABPs in disordered environments remains poorly understood~\cite{Reichhardt2014,Chepizhko2013,Dhar2024,Mattingly2025}. 
In particular, it remains unclear how mechanical softness controls the competition between confinement and escape mentioned above, or how translational and rotational fluctuations modify this competition. A question directly relevant to microfluidic and filtration devices, where the tuning of environmental mechanics offers a route to control particle transport, trapping, and separation~\cite{Yang2017,Kaehr2009,Park2008}.

Motivated by these considerations, we ask how the mechanical response of a disordered environment changes the way active particles explore, escape, and become localized. In particular, we seek to understand whether increasing obstacle stiffness simply suppresses particle motion, as expected for rigid confinement, or whether mechanical softness can instead create an intermediate
regime that facilitates transport. For this, we consider a minimal model of non-interacting ABPs moving through a two-dimensional (2D) confined, flat channel containing randomly distributed circular soft obstacles. 
By independently tuning the obstacle stiffness $k$ and the strengths of translational and rotational fluctuations, we isolate the roles of confinement, noise-assisted escape, and orientational persistence in determining the long-time dynamics of ABPs. 
This provides a simple framework for understanding how activity and environmental mechanics together control the diffusive nature, localization, and directed motion of ABPs in disordered environments.

The remainder of this article is organized as follows. In Sec.~\ref{sec:model}, we introduce the model describing the dynamics of ABPs in a 2D flat channel. Section~\ref{sec:transport} presents the transport characteristics, e.g., mean velocity and diffusive behavior of the ABPs. Finally, Secs.~\ref{sec:discussion} and~\ref{sec:conclusions} present the discussion and conclusions, respectively.

\section{MODEL}
\label{sec:model}

\begin{figure}[ht!]
\centering
\includegraphics[width=1\columnwidth]{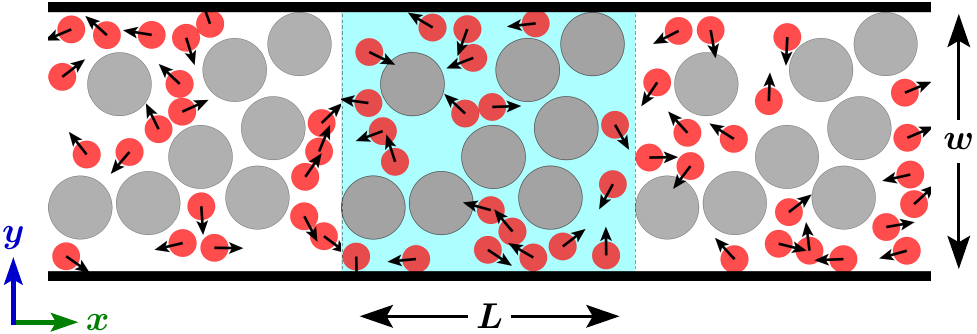}
\caption{Schematic of a two-dimensional (2D) flat channel containing randomly distributed soft obstacles (gray disks). The shaded region indicates a periodic unit cell of length $L$, and $w$ denotes the channel width. Active Brownian particles (red) move through the disordered environment with a self-propulsion force $F_0$, while the black arrows indicate their instantaneous orientations $\hat{n}(t)$.
}
\label{Fig.1}
\end{figure}

Consider the overdamped dynamics of ABPs suspended in a thermal bath and confined within a 2D flat channel of length $L$ and width $w$, as illustrated in Fig.~\ref{Fig.1}.
The channel contains a heterogeneous environment composed of randomly distributed circular soft obstacles of radius $R_0$, representing quenched disorder. The obstacle configuration remains fixed in space, introducing mechanical heterogeneity into the system. The particle position is denoted by $\vec{r}$, and its orientation is described by the unit vector $\hat{n}(t) = (\cos \theta(t), \sin \theta(t))$, where $\theta(t)$ defines the instantaneous propulsion direction. The particle self-propels with a constant velocity $v_0 \,\hat{n}$, where $v_0$ is the propulsion speed.
The dynamics are governed by the overdamped Langevin equations~\cite{Zeitz2017}
\begin{align}
\gamma_t \frac{d\vec{r}}{dt} &= F_0 \hat{n} + \vec{F}_{\mathrm{int}} + \sqrt{2 \gamma_t k_B T}\,\vec{\xi}(t), \\
\gamma_r \frac{d\theta}{dt} &= \sqrt{2 \gamma_r k_B T}\,\chi(t),
\end{align}
where $F_0 = \gamma_t v_0$ is the self-propulsion force. Here, $\gamma_t$ and $\gamma_r$ denote the translational and rotational friction coefficients, respectively, and $k_B T$ represents thermal energy. The stochastic terms $\vec{\xi}(t)$ and $\chi(t)$ are independent Gaussian white noises with zero mean, satisfying $\langle \xi_i(t)\xi_j(t') \rangle = \delta_{ij}\delta(t-t')$ and $\langle \chi_i(t)\chi_j(t') \rangle = \delta_{ij}\delta(t-t')$.
The translational and rotational dynamics are characterized by the diffusion coefficients $D_t$ and $D_r$, respectively. These are related to the corresponding friction coefficients through $D_t=k_{\mathrm B}T/\gamma_t$ and $D_r=k_{\mathrm B}T/\gamma_r$. Here, $D_t$ characterizes the strength of translational thermal fluctuations, whereas $D_r$ controls the orientational persistence of the active-particle motion. 
In the present study, $D_t$ and $D_r$ are varied independently to examine their roles in transport characteristics.

\begin{figure}[b!]
\centering
\includegraphics[width=0.95\columnwidth]{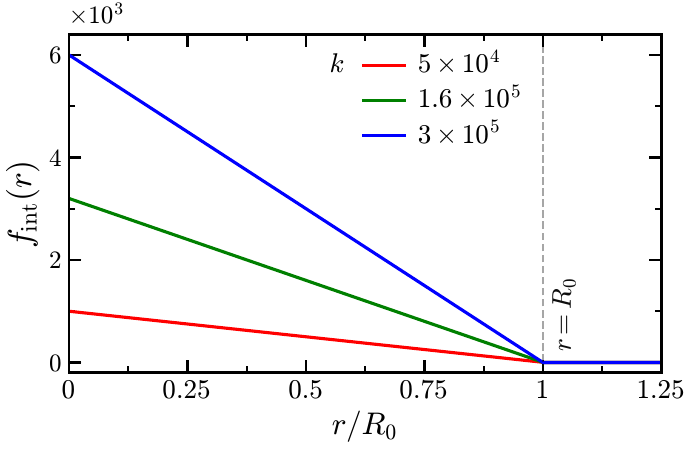}
\caption{Particle-obstacle interaction force $F_{\rm int}(r)/(\gamma_t v_0)$
for different obstacle softness $k$, shown as a function of the $r/R_0$. The dashed line marks the obstacle surface, $r=R_0$, beyond
which the interaction force vanishes.}
\label{fig:sch}
\end{figure}

The fraction of area occupied by the obstacles of radius ($R_0$) can be estimated as $\eta = m\,\pi {R_0}^2/A$, where $m$ is the number of obstacles in a single cell and $A=wL$ is the area of the cell. Since the randomly distributed obstacles are allowed to overlap, $\eta$ does not represent the actual fraction of the channel area covered by obstacles. For the Poisson distribution considered here, the corresponding actual area fraction is $\Phi=1-\exp(-\eta)$ \cite{book}.
The particles experience elastic interactions with the obstacles 
$\vec{F}_\text{int}$ = $F_x \hat{e_x}$ + $F_y \hat{e_y}$, which is assumed to be of the linear spring form~\cite{Khatri2020}
\begin{equation}
\label{eq:interaction}
\vec{F}_\mathrm{int} =  K \sum_{j=1}^{n} (R_0 - r_{ij}) \hat{r_{ij}},   \ \text{for} \,\,\ r_{ij} < R_0 \,,
\end{equation}
where $K$ controls the particle–obstacle interaction and thus represents the effective obstacle stiffness (same for all the obstacles). A finite value of $K$ accounts for the fact that biological and other porous media are not perfectly rigid and can offer different degrees of resistance to particle motion.

The summation runs over all obstacles that overlap with particle \(i\). Furthermore, $r_{ij}$ represents the center-to-center distance between particle $i$ and obstacle $j$. When $r_{ij} < R_0$, the obstacle exerts a harmonic repulsive force on the particle. In contrast, when $r_{ij} \geq R_0$, the particle and obstacle do not interact.
Note that a larger value of $K$ corresponds to a stronger repulsive interaction and therefore to more rigid obstacles, whereas smaller values of $K$ represent softer obstacles, which is also illustrated in Fig.~\ref{fig:sch}. 
Thus, for small $K$, particles can penetrate more deeply into the obstacle interaction region, and the obstacles behave as soft barriers. At intermediate $K$, particle penetration decreases, indicating a semi-soft regime. For large $K$, the strong repulsive force and high potential barrier inhibit penetration, so the obstacles effectively behave as rigid, as further illustrated by the representative particle trajectories shown in the results section.
Therefore, $K$ directly controls the obstacle softness and the strength of the particle-obstacle interaction.

For convenience, we nondimensionalize the Langevin equations using the channel periodicity $L$ as the characteristic length scale and $\tau_t = L/v_0$ as the characteristic time scale.
The dimensionless position vector and time are given by $\vec{r} \to \vec{r}/L$ and $t \to t/\tau$, respectively.
The dimensionless Langevin equation reads,
\begin{align} 
  \label{eq:lan-dl}
	 \frac{d\vec{r}}{d t} & = \hat{n} + \vec{f}_{\text{int}}  +  \sqrt{2 D_t} \, \vec{\xi}(t) \\
   \label{eq:lan-dlth}
	\frac{d\theta}{d t} & = \sqrt{2 D_r} \, \chi(t)  \,,
\end{align}
Here, $\vec f_{\mathrm{int}} = \vec F_{\mathrm{int}}/(\gamma_t \, v_0)$ and $k = K L/(\gamma_t \, v_0)$
are the dimensionless particle--obstacle interaction force and obstacle stiffness, respectively. 
$D_t = k_B T/(\gamma_t\, Lv_0)$ and $D_r = k_B T\, L/(\gamma_r \,v_0)$ are the dimensionless translational and rotational diffusion constants, respectively. 
We use these dimensionless quantities hereafter.

\subsection{Numerical Simulation}
\label{subsec:NS}

In our simulations, the obstacle centers are randomly generated from a uniform distribution within a simulation cell of length $L$ and width $w$, yielding a Poissonian spatial distribution of obstacles. Once generated, the obstacle realizations remain fixed throughout the simulation, thereby representing quenched disorder. ABPs are modeled as point particles with randomly chosen initial positions and orientations within the cell. The Langevin Eqs.~\ref{eq:lan-dl}\,\&~\ref{eq:lan-dlth} are solved using the standard stochastic Euler algorithm with an integration time step $\Delta t \leq 10^{-4}$ over $5\times10^2$ independent trajectories. 
The boundary conditions at the channel walls in the transverse ($y$) direction are considered as follows. When a particle encounters a wall, its position is reflected back into the channel, while its orientation $\hat{n}$ remains unchanged. Consequently, the particle slides along the channel boundary until rotational diffusion reorients its propulsion direction toward the channel interior (sliding boundary condition)~\cite{Khatri2019, Volpe2014, Ghosh2013, Reichhardt2017, Gupta2023}. 
Periodic boundary conditions are imposed along the longitudinal ($x$) direction. Whenever a particle crosses either boundary at $x=0$ or $x=L$, it is reinserted through the opposite boundary of the simulation cell, thereby maintaining spatial periodicity. For the calculation of particle-obstacle interactions, the particle position is mapped back into the fundamental simulation cell of length $L$. However, transport observables, such as the mean velocity and mean-square displacement, are evaluated using the unwrapped longitudinal particle displacement. This ensures that the periodic remapping of the particle position does not artificially affect the long-time transport properties. Throughout the study, we set the dimensionless obstacle radius to $R_0=0.02$ and the channel width to $w=2.04/(2\pi)$. The mean-square displacement (MSD) is computed as a function of time, whereas the mean velocity is evaluated from the long-time particle trajectories over the interval $t\in[t_i,t_f]$, after the initial transient, with $t_f=3\times10^4$. 

Note that the packing fraction $\eta$ of the obstacles plays an important role in determining the transport behavior of the particles. In our earlier study~\cite{Zeitz2017, Khatri2020}, we observed that passive particles exhibit obstacle-induced trapping for $\eta \geq 0.4$ in a sinusoidally shaped channel. Motivated by this observation, we fix $\eta = 0.4$ throughout the present study and systematically investigate the effects of obstacle stiffness and the active-particle parameters.
Unless otherwise stated, the same quenched obstacle realization is used for all systematic parameter sweeps; this configuration is generated using the Numerical Recipes pseudorandom-number generator \texttt{ran2} with a fixed random seed (\texttt{iseed} = 40000). Keeping the disorder configuration fixed allows us to isolate the effects of obstacle stiffness $k$, activity strength, and translational and rotational diffusion, without introducing additional realization-to-realization variability. The influence of the specific obstacle realization is examined separately in Sec.~\ref{subsec:obsr}.

\section{Transport characteristics}
\label{sec:transport}

Since the ABPs are confined in the transverse direction ($y$) of the channel, which is narrow, we compute the transport characteristics, i.e., the mean velocity $\langle v \rangle$ and mean-squared displacement (MSD) along the length of the channel ($x-$ axis). 
In the long-time limit, $\langle v \rangle$ is defined as
\begin{align}
	\label{eq:meanvel}
	\langle v \rangle & = \lim_{t\to\infty} \frac{\langle x(t) \rangle}{t} \,,
\end{align}
where $\langle \cdot \rangle$ denotes an ensemble average.
The corresponding MSD, which is the variance of the particle positions along the channel axis, is calculated as 
\begin{equation}
    \langle \Delta x^2(t)\rangle
    =
    \langle x^2(t)\rangle
    -
    \langle x(t)\rangle^2\,,
    \label{eq:msd}
\end{equation}
The diffusive behavior of the particles is characterized by the scaling
relation of the MSD,
\begin{equation}
    \langle \Delta x^2(t)\rangle \propto t^{\alpha},
    \label{eq:msd_scaling}
\end{equation}
where the exponent $\alpha$ determines the nature of the diffusion process.
In particular,  $\alpha = 1$ corresponding to normal diffusion, $\alpha < 1$ to subdiffusion, $\alpha > 1$ to superdiffusion, and $\alpha \approx 0$ indicating localization. The instantaneous scaling exponent is defined as~\cite{Breoni2020, Gupta2024, Sinha2026}
\begin{equation}
    \alpha(t)
    =
    \frac{d\ln \langle \Delta x^2(t)\rangle}{d\ln t}.
    \label{eq:alpha_t}
\end{equation}
Using the defined transport quantities, we systematically investigate how obstacle softness and translational and rotational diffusion constants govern the diffusive transport of ABPs.
\begin{figure}[hbt!]
     	\centering
        \includegraphics[width=0.95\linewidth]{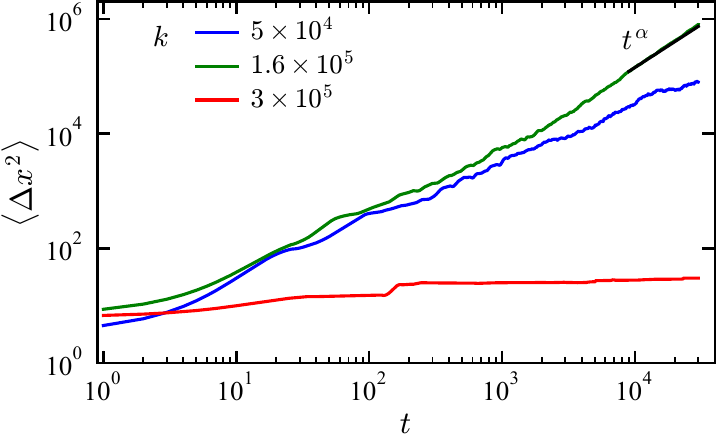}
     	\caption{
     		Mean-square displacement $\langle \Delta x^2(t)\rangle$ as a function of time $t$ (Eq.~\ref{eq:msd}) for different obstacle softness $k$. Here, we set $D_t =1$, $D_r =1$, $\eta =0.4$, and $R_0 = 0.02$. }
     	\label{fig:msd_softness}
     \end{figure}
\begin{figure*}[hbt!]
\centering
\includegraphics[width=0.9\linewidth]{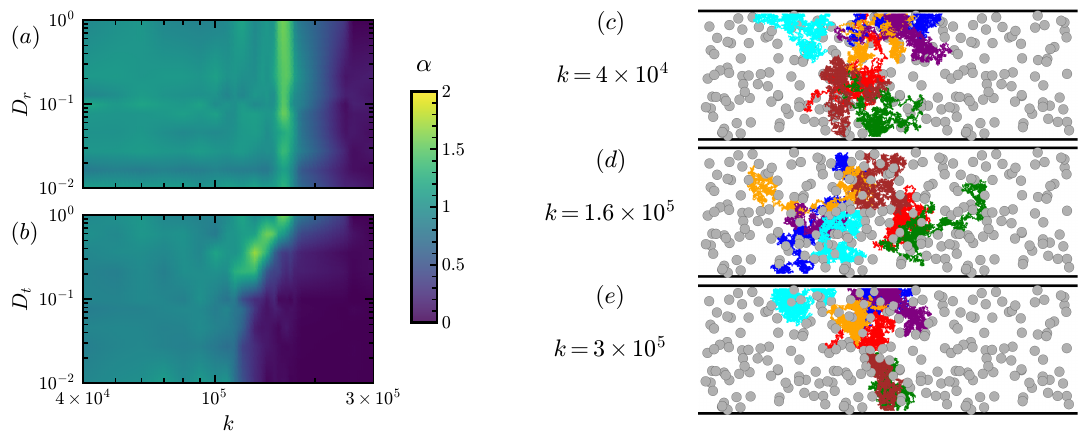}
\caption{
The state diagram showing the long-time anomalous diffusion exponent $\alpha$ (Eq.~\ref{eq:alpha_t}) as a function of obstacle softness $k$.
($a$) Variation with rotational diffusion $D_r$ at fixed $D_t=1$.
($b$) Variation with translational diffusion $D_t$ at fixed $D_r=1$. 
Long-time trajectories of active Brownian particles in a two-dimensional channel for different obstacle softness values: 
($c$) soft obstacles ($k = 4\times10^{4}$), 
($d$) semi-soft obstacles ($k = 1.6\times10^{5}$), and 
($e$) hard obstacles ($k = 3\times10^{5}$) for $D_t = D_r = 1$, $\eta =0.4$, and $R_0 = 0.02$.
}
\label{fig:state_diagram}
\end{figure*}

\subsection{Softness-dependent diffusion and localization}

We first examine the role of obstacle softness  $k$ in the diffusive transport of ABPs.
Figure~\ref{fig:msd_softness} shows the MSD, $\langle \Delta x^2(t) \rangle$ as a function of time $t$ for various strengths of $k$ at fixed diffusion constants $D_t = D_r = 1$. 
To characterize the transport regimes observed in the MSD curves, we determine the exponent $\alpha$ in the long-time limit using Eq.~\ref{eq:msd_scaling}. 
In the current study, $\alpha$ is obtained from a linear fit to the MSD on a log-log scale over the last decade of the simulation time ($3\times10^3 \leq t \leq 3\times10^4$). This fitting window is chosen to capture the long-time scaling behavior while minimizing the influence of initial transients. The uncertainty in $\alpha$ was assessed through a systematic fitting-window sensitivity analysis across the investigated obstacle stiffness values. Based on this analysis, we adopt a representative uncertainty of approximately $\pm 0.05$.
For $k = 5\times10^4$, representing soft obstacles, the MSD grows approximately linearly with time (see Fig.~\ref{fig:msd_softness}), corresponding to normal diffusive behavior ($\alpha\simeq1$). In this regime, the particle-obstacle interaction is sufficiently weak and has little impact on particle diffusion, as reflected in the observed normal diffusive behavior. These dynamics closely resemble free-space active Brownian motion, where long-time diffusion arises from the combined effects of persistent propulsion and stochastic fluctuations~\cite{Bechinger2016, Zottl_2016}.

As $k$ increases, the softness of the obstacles decreases, leading to clear deviations from linear growth in the MSD curves. MSD slows down with $t$, indicating the emergence of anomalous diffusive behavior. The particles interact more strongly with the obstacles, which imposes higher restrictions on their motion. Consequently, particles spend longer times in locally confined regions formed by the surrounding obstacles.
The interplay between self-propulsion, thermal fluctuations, and obstacle-induced confinement modifies the particle transport, giving rise to nonlinear MSD growth~ \cite{Bechinger2016, Zottl_2016}. However, the resulting behavior is highly sensitive, particularly to the translational ($D_t$) and rotational ($D_r$) diffusion coefficients. Depending on the relative strengths of $D_t$ and $D_r$, this regime may exhibit either subdiffusive ($\alpha<1$) or superdiffusive ($\alpha>1$) dynamics over extended time intervals, shown in Fig.~\ref{fig:state_diagram}.

Furthermore, for sufficiently hard obstacles (e.g., $k \gtrsim 3\times10^{5}$), the MSD approaches a plateau at long times, indicating localization of the particle trajectories.
In this regime, the obstacles become effectively rigid. As a result, obstacles impede particle motion.
For soft and semi-soft obstacles, particles can escape from locally confined regions through the combined effects of self-propulsion and thermal fluctuations. In contrast, for hard obstacles (large $k$), the strong repulsive interaction reduces penetration through the obstacles, leading to particle trapping within the obstacles' induced cavities.

To further characterize the transport regimes identified from the MSD curves in Fig.~\ref{fig:msd_softness}, we construct the state diagram shown, which shows the diffusion exponent $\alpha$ as a function of $k$ for different strengths of $D_t$ and $D_r$. For soft obstacles, $k\ (\sim4\times10^4)$, weak particle–obstacle interactions result in predominantly diffusive transport $\alpha\approx1$, consistent with the weak confinement observed in Fig.~\ref{fig:state_diagram}$(c)$. As $k$ increases, the transport becomes more sensitive to $D_t$ and $D_r$. In the intermediate $k$ regime, subdiffusive ($\alpha<1$), diffusive ($\alpha\approx1$), and superdiffusive ($\alpha>1$) behaviors coexist throughout the parameter space, the largest variation in $\alpha$ occurring around  $k\sim1.62\times10^{5}$ [see Fig.~\ref{fig:state_diagram} $(a,b,d)$]. This regime therefore represents a parameter-dependent crossover governed by the interplay between active persistence, obstacle stiffness, and noise-induced escape.
The dependence on $D_r$ reflects the role of orientational persistence. Smaller $D_r$ increases the persistence time, allowing longer active runs and thereby promoting superdiffusive transport ($\alpha>1$), as observed in Fig.~\ref{fig:state_diagram}$(a)$. Importantly, obstacle-induced confinement suppresses particle motion, leading to subdiffusive behavior($\alpha<1$)~\cite{Bechinger2016,Zottl_2016}. Conversely, increasing $D_t$, however, promotes noise-assisted escape from confined regions created by the surrounding obstacles~\cite{Condamin2007,Holcman2014,Goswami2024}, thereby shifting the onset of localization toward larger $k$, as shown in Fig.~\ref{fig:state_diagram}($b$).
At sufficiently large $k (\sim 3 \times10^{5})$, strong obstacle interactions confine the particles within obstacle-induced cavities [Fig.~\ref{fig:state_diagram}$(a,b,e)$], resulting in a localized state ($\alpha \to 0$). A similar disorder-induced localization or trapped state has been reported for both passive and active particles in heterogeneous environments~\cite{Bauer2010,Reichhardt2014,Sposini2022}.

\subsection{Obstacle induced current}
\begin{figure}[h!]
\centering
\includegraphics[width=1\linewidth]{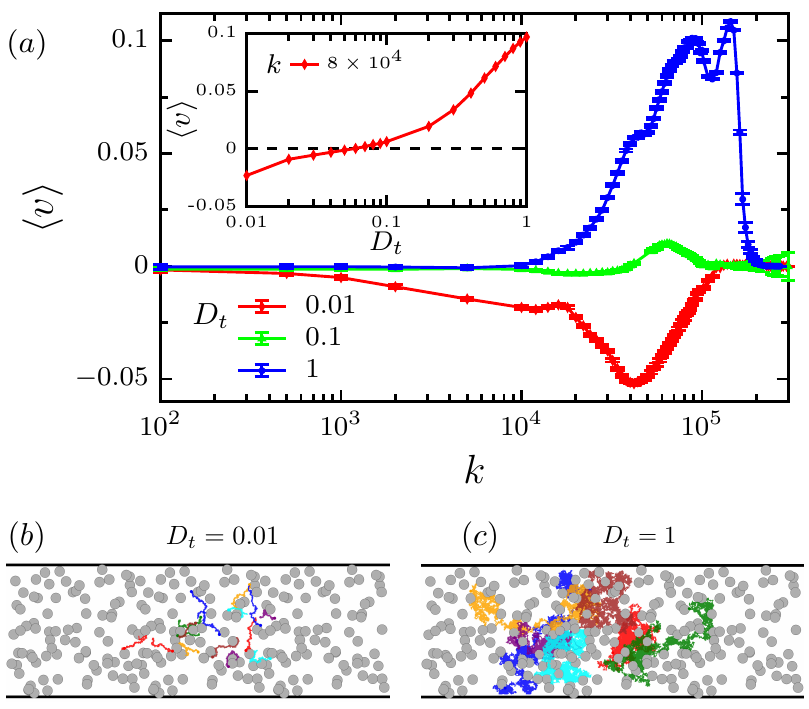}
\caption{
($a$) The mean velocity $\langle v \rangle$ as a function of obstacle softness $k$ for various strengths of translational diffusion constant $D_t$. ($b$) and $(c)$ depicts the steady state trajectories of ABPs for $k=8 \times 10^4$. 
The inset in panel $(a)$ represents the $\langle v \rangle$ as a function of $D_t$ for a particular value of obstacle softness $k$. 
Other parameters in the system are set as follows: $D_r = 0.01$, $\eta =0.4$, and $ R_0 = 0.02$.}
\label{fig:dt}
\end{figure}
\begin{figure}[hbt!]
    \centering
    \includegraphics[width=1\columnwidth]{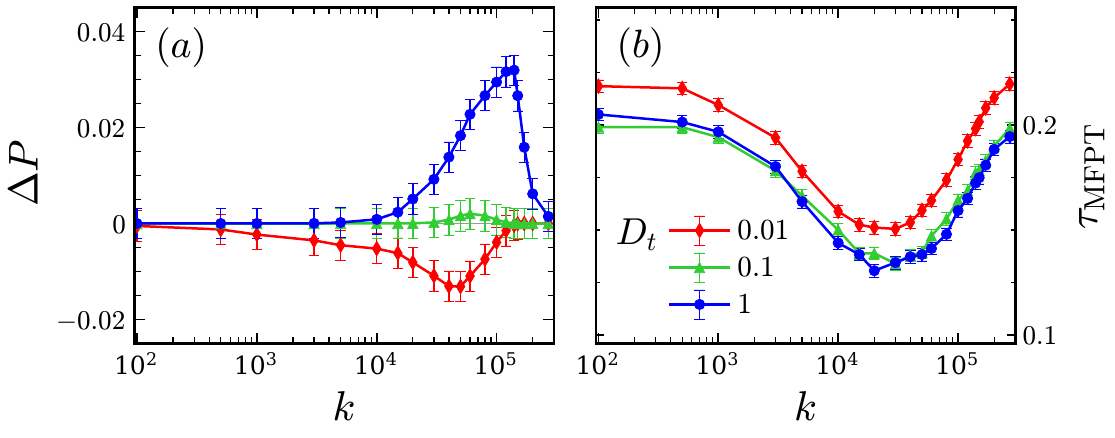}
    \caption{
    $(a)$ Escape asymmetry $\Delta P$ and
    $(b)$ mean first-passage time $\tau_{\mathrm{MFPT}}$ (Eq.~\ref{eq:mfpt}) as functions of obstacle softness $k$ for different
    translational diffusion coefficients $D_t$. The parameters are the same as those in Fig.~\ref{fig:dt}$(a)$.
    }
    \label{fig:mfpt}
\end{figure}

Now we examine the mean velocity $\langle v \rangle$ of ABPs in the presence of soft obstacles. 
We fix the rotational diffusion at some lower value, i.e., $D_r=0.01$ (high orientational persistence), and vary $D_t$. 
Figure~\ref{fig:dt}($a$) depicts the variation of $\langle v \rangle$ with $k$ for different strengths of $D_t$. For $k \to 0 $, $\langle v\rangle$ vanish for any value of $D_t$. In this limit, the obstacles are extremely soft and exert a negligible influence on the particle motion. Consequently, the particles effectively move in a symmetric environment, resulting in $\langle v\rangle \approx 0$. 
As $k$ increases, i.e., as the softness of the obstacles decreases, particles feel the obstacles more strongly. 
A non-monotonic variation in $\langle v\rangle$ emerges from the competition between obstacle-induced confinement and particle escape dynamics. 
For larger values of $D_t$, a pronounced peak appears at intermediate values of $k$, indicating enhanced directed motion. In this regime, the obstacle-induced confinement is sufficiently strong to influence particle trajectories, while the intrinsic active force and thermal noise of the particle facilitate exploration of the disordered landscape and escape from localized configurations. The competition between these two effects gives rise to enhanced transport. For small $D_t$, thermal fluctuations are weak, and particles remain strongly constrained by the obstacle geometry; as a result, the height of the peak decreases. At very low translational noise ($D_t=0.01$), the mean velocity $\langle v \rangle$ even becomes negative due to trapping and asymmetric scattering at intermediate values of $k$. See Fig.~\ref{fig:dt}$(b)$, which depicts the steady state behavior of a few particles in a single cell. 
This behavior depends on the strength of $D_r$. In the present case, we considered $D_r = 0.01$, which corresponds to a relatively high persistence length ($l_p = v_0/D_r$). 
When rotational dynamics dominate translational diffusion, the interplay between persistent active motion and obstacle-induced trapping can lead to a negative particle current~\cite{Borba2020, Chugh2023}. For a given quenched obstacle realization, varying $D_t$ can reverse the mean current. The direction of the reversal, however, can depend on the specific realization of the obstacle.

The inset of Fig.~\ref{fig:dt}($a$) further highlights this behavior at fixed $k=8\times10^4$, where $\langle v\rangle$ changes sign from negative to positive with increasing $D_t$, indicating a current reversal. 
Physically, this reversal occurs because the net movement of ABPs in the forward direction increases with $D_t$. 
Furthermore, as $D_t$ increases, particles spread out, leading to greater randomness in particle trajectories. 
Thus, ABPs can easily escape from the cavities formed by the obstacles. 
This mechanism is supported by the steady-state trajectories shown in Fig.~\ref{fig:dt}($c$). 
With further increasing $k$, obstacles become hard, and the particles are confined 
within obstacle-induced cavities, resulting in $\langle v\rangle \to 0$. 
Overall, the transport exhibits a non-monotonic dependence on obstacle softness, with the maximum transport occurring at intermediate values of $k$, where obstacle-induced confinement and noise-assisted escape are optimally balanced.

To gain further insight into the non-monotonic current observed in Fig.~\ref{fig:dt}$(a)$, we examine the particle transport in terms of the mean first-passage time (MFPT) and escape probabilities,  which provide useful measures of escape dynamics in stochastic systems~\cite{Hanggi1990,Redner2001}.
Starting from an initial position $x_0 = 0$, we define the first-passage time as the time required for a particle to reach either $x = \pm L/2$ for the first time. 
The corresponding MFPT is given by
\begin{equation}
\tau_{\mathrm{MFPT}}(k)=\frac{1}{N}
\sum_{i=1}^{N}T_i(k),
\label{eq:mfpt}
\end{equation}
where $N$ is the total number of particles and  
$T_i(k)$ is the first-passage time of the $i^\text{th}$ particle which is given as 
\begin{equation}
T_i(k)=\min\left\{t>0:
|x_i(t)|=\frac{L}{2}\right\},
\end{equation}
with $x_i(t)$ denoting the longitudinal position of the $i^\text{th}$ particle. To quantify the particle escape, we calculate the probabilities $P_+(k)$ and $P_-(k)$ of reaching the right ($+L/2$) and left ($-L/2$) boundaries, respectively. The corresponding particle counts are $N_+$ and $N_-$. 
The difference between $P_+(k)$ and $P_-(k)$ is 
defined as $\Delta P(k) = P_+(k)-P_-(k)$. A positive (negative) value of $\Delta P$ indicates preferential escape along the positive (negative) longitudinal direction. 
Using $\Delta P(k)$ and $\tau_{\mathrm{MFPT}}(k)$, we estimate the passage-based velocity as 
\begin{equation}
v_{\mathrm{MFPT}}(k)=
\frac{L}{2}
\frac{\Delta P(k)}{\tau_{\mathrm{MFPT}}(k)}.
\end{equation}
Figure~\ref{fig:mfpt}$(a)$ shows the variation of $\Delta P$ with obstacle stiffness $k$ for different strengths of $D_t$. 
For $D_t = 0.01$, the negative escape asymmetry is consistent with the negative current observed in Fig.~\ref{fig:dt}$(a)$. In contrast, for $D_t = 0.1$ and $1$, the positive $\Delta P$ indicates preferential motion along the positive longitudinal direction. 
The corresponding MFPT is depicted in Fig.~\ref{fig:mfpt}$(b)$. 
For low $k$, which is equivalent to the no-obstacle case, the corresponding MFPT is high due to the random movement of the ABPs. However, as $k$ increases, particles feel the presence of the obstacles, which facilitates 
the directed transport. As a result, MFPT exhibits a minimum at intermediate $k$. At larger $k$, stronger obstacle interactions increase the passage time by restricting particle motion. 
Thus, the non-monotonic current observed in Fig.~\ref{fig:dt}$(a)$ can be interpreted in terms of the combined effects of escape asymmetry and the passage time.

\begin{figure}[hbt!]
	\centering
    \includegraphics[width=0.95\columnwidth]{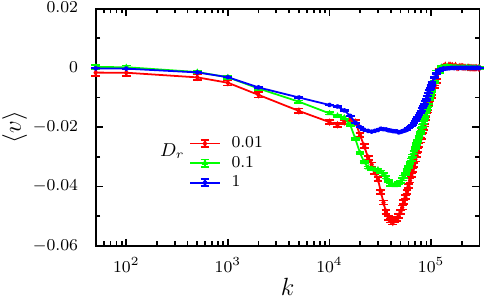}
	\caption{
    The mean velocity $\langle v \rangle$ as a function of obstacle softness $k$ for different values of the rotational diffusion constant $D_r$. Other parameters in the system are set as follows: $D_t = 0.01$, 
    $\eta =0.4$, and $R_0 = 0.02$.
    }
	\label{fig:dr_plot}
\end{figure}
Next, we investigate how orientational fluctuations influence $\langle v \rangle$ by varying $D_r$ while keeping $D_t=0.01$ fixed. Figure~\ref{fig:dr_plot} shows the variation of $\langle v\rangle$ with obstacle softness $k$ for different strengths of $D_r$. For $k\to0$, $\langle v\rangle \to 0$ for all $D_r$, since the obstacles are extremely soft and particles effectively do not feel their presence.
As $k$ increases, obstacle-particle interactions become significant and a negative drift emerges at intermediate values of $k$. 
Note that the direction of $\langle v \rangle$ depends on the arrangement of obstacles, as discussed in the following section.
The magnitude of this negative $\langle v \rangle$ increases as $D_r$ decreases. At low $D_r$, the orientational persistence time is long, allowing particles to maintain their direction of motion for extended periods. Consequently, the effect of obstacle-induced deflections accumulates over many collisions, resulting in higher $\langle v \rangle$. 
In contrast, increasing $D_r$ enhances rotational fluctuations, causing particles to reorient more frequently. 
As a result, the magnitude of $\langle v\rangle$ decreases and gradually approaches zero. For very large values of $k$, corresponding to nearly hard obstacles, particle motion becomes strongly restricted by the obstacle network, and $\langle v\rangle$ again approaches zero for all $D_r$.

\subsection{Effect of obstacle realization}
\label{subsec:obsr}

\begin{figure}[hbt!]
\centering
 \includegraphics[width=1\columnwidth]{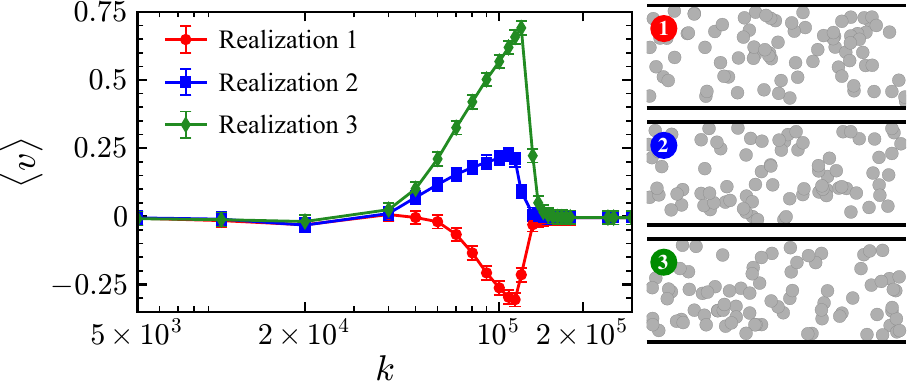}
\caption{The right panels show three obstacle realizations, where the gray disks denote fixed obstacles. 
The left panel shows the corresponding mean velocity $\langle v\rangle$ as a function of obstacle softness $k$. 
The magnitude and sign of $\langle v\rangle$ depend on the specific spatial realization of obstacles. For realizations 1, 2, and 3, we use the \texttt{iseed} values of $1.5\times10^5$, $8\times10^4$, and $10^5$, respectively. Other parameters are set as follows: $D_r=D_t=1$, $\eta=0.4$, and $R_0=0.02$.}
\label{fig:seed}
\end{figure}

In the present study, the obstacle centers are generated randomly and remain fixed throughout the simulation, corresponding to quenched disorder. To examine the influence of disorder, we examine the behavior of $\langle v\rangle$ for a few independent obstacle realizations generated from different random seeds. 
The right panels of Fig.~\ref{fig:seed} show three obstacle realizations generated using different \texttt{iseed} values, while the left panel presents the corresponding $\langle v\rangle$ as a function of $k$.

Although all realizations have the same obstacle density and model parameters, differences in the spatial arrangement of obstacles lead to noticeable variations in both the magnitude and the sign of $\langle v\rangle$. Despite these realization-dependent variations, the overall qualitative behavior of $\langle v \rangle$ remains remarkably consistent across all realizations. In particular, $\langle v \rangle$ remains small for very soft obstacles, increases to a maximum at an intermediate obstacle softness ($\sim 10^5$), and decreases again when the obstacles become sufficiently rigid. This consistent non-monotonic dependence indicates that the existence of an optimal obstacle softness is a robust feature, which helps in obtaining finite $\langle v \rangle$.  

\section{Discussion}
\label{sec:discussion}

The findings of the present study are consistent with reports of confinement- and noise-driven dynamics for bacteria in porous media \cite{Bhattacharjee2019}, active particles in disordered landscapes \cite{Zeitz2017, Morin2017}, and active colloids under confinement \cite{Bechinger2016}, and with disorder-induced transport suppression reported for passive and active particles alike \cite{Bauer2010, Reichhardt2014, Sposini2022}. 
The role of $D_t$ in facilitating escape from obstacle-induced traps is also consistent with diffusion-controlled escape in crowded or porous environments~\cite{Condamin2007, Holcman2014, Goswami2024}. In contrast to conventional rigid-obstacle descriptions, the present work identifies obstacle softness itself as a control parameter: soft obstacles allow partial penetration of the obstacle field, thereby modifying the balance between trapping and escape. 
Furthermore, for a symmetric periodic arrangement of obstacles, the mean velocity remains close
to zero due to the absence of spatial asymmetry along the longitudinal direction.
A natural extension of the present study would be to introduce an external bias and investigate the resulting drift velocity as a function of obstacle stiffness. This could provide further insight into the interplay between external driving, active forces, obstacle softness, and thermal fluctuations in determining particle transport.
Overall, these results provide a compact physical framework for understanding the diffusive transport of active particles in complex and disordered media with potential relevance to biological systems, porous media, and microfluidic devices, and suggest a possible route for controlling particle transport, trapping, and separation~\cite{Yang2017, Kaehr2009, Park2008, MacDonald2003, Petrie2014, Friedl2009, Goswami2025}.

\section{Conclusion}
\label{sec:conclusions}

In this work, we investigated the transport of active Brownian particles moving through a two-dimensional disordered landscape of soft obstacles. 
The present results demonstrate that transport in a disordered soft environment is governed by the interplay between obstacle-induced confinement, noise-assisted escape, and orientational persistence. In particular, the obstacle stiffness $k$ serves as a key control parameter, driving a crossover from normal diffusion through an intermediate regime of anomalous diffusion to localization. 
Within this intermediate regime, translational diffusion $D_t$ facilitates escape from obstacle-induced traps and systematically shifts the onset of localization toward larger $k$ values, while rotational diffusion $D_r$ controls orientational persistence and thereby influences the intermediate anomalous transport regime.
Furthermore, the mean velocity $\langle v\rangle$ exhibits a striking nonmonotonic dependence on obstacle stiffness $k$.
For sufficiently large $D_t$, $\langle v \rangle$ exhibits a pronounced peak at intermediate $k$, arising from the competition between obstacle-induced confinement and noise-assisted escape, whereas at low $D_t$, weak thermal fluctuations are insufficient to assist escape, and $\langle v \rangle$ can even become negative due to trapping and asymmetric scattering. The analysis of the mean first-passage time (MFPT) and escape asymmetry further supports the non-monotonic behavior of the mean velocity, with the MFPT exhibiting a minimum at intermediate $k$. The magnitude and direction of the particle current depend on the specific realization of the quenched obstacle, while the non-monotonic dependence on $k$ persists across the realizations considered.
This behavior highlights that obstacle softness, together with noise parameters, determines whether transport is enhanced or suppressed.
Our results demonstrate that the mechanical properties of the environment, not just its geometry, can be used to regulate the transport of active particles in heterogeneous media. This is relevant to a broad range of biological and synthetic systems, including bacterial motion in porous media, active colloids in structured environments, and cell migration through mechanically heterogeneous extracellular matrices \cite{Bhattacharjee2019,Bechinger2016,Friedl2009,PhysRevLett.117.198001,Lo2000,Mahmud2009}. 
A natural extension of this work would be to explore how obstacle density, particle crowding, or three-dimensional confinement further shape this softness-controlled transport.

\section{ACKNOWLEDGMENT}

The authors acknowledge financial support from the ANRF, Government of India, project-wide CRG/2023/006186, and the University Grants Commission (UGC) India Fellowship in Science. 
The authors acknowledge the National Supercomputing Mission (NSM), Government of India, for the computing resources of PARAM Shakti at IIT Kharagpur.

\section{Data availability}

The data that support the findings of this study are available from the corresponding author upon reasonable request.


%

\end{document}